\documentclass[%
 reprint,
 amsmath,amssymb,
 aps,
]{revtex4-1}

\usepackage{graphicx}% Include figure files
\usepackage{dcolumn}% Align table columns on decimal point
\usepackage{bm}% bold math
\usepackage[rgb]{xcolor}
\usepackage[normalem]{ulem} % for strikethrough text
\usepackage{multirow}
\usepackage{booktabs}
\usepackage{float}
\usepackage{tabularx}
\usepackage{hyperref} % do działania linków
\usepackage{tikz}
\usepackage{algorithm}
\usepackage{tikz}
\usetikzlibrary{arrows.meta, positioning}
\usepackage{appendix}
\usepackage{color}

\begin{document}

%%%%%%%%%%%%%%%%%%%%%%%%%%%%%%%%%%%%%%%%%%%%%%%%%%%%%%%%%%%%%%%%%%%%%%%%%%%%%%%%%%%%%%

\title{Hidden structure of decoherence fluctuations in superconducting qubits}
%\title{Temporal structure of decoherence fluctuations in superconducting qubits}

%%%%%%%%%%%%%%%%%%%%%%%%%%%%%%%%%%%%%%%%%%%%%%%%%%%%%%%%%%%%%%%%%%%%%%%%%%%%%%%%%%%%%%

\author{Dominik Szcz{\c{e}}{\'s}niak$^{1}$}
\email{d.szczesniak@ujd.edu.pl}
\author{Katarzyna Pluta$^{1}$}
\author{Johann Gil$^{1}$}
\author{Ewa A. Drzazga-Szcz{\c{e}}{\'s}niak$^{2}$}
\author{Manas Sajjan$^{3}$}
\author{Sabre Kais$^{4,5}$}

%%%%%%%%%%%%%%%%%%%%%%%%%%%%%%%%%%%%%%%%%%%%%%%%%%%%%%%%%%%%%%%%%%%%%%%%%%%%%%%%%%%%%%

\affiliation{
${^1}$Institute of Physics, Faculty of Science and Technology, Jan D{\l}ugosz University in Cz{\c{e}}stochowa, 13/15 Armii Krajowej Ave., 42200 Cz{\c{e}}stochowa, Poland\\
${^2}$Department of Physics, Faculty of Production Engineering and Materials Technology, Cz{\c{e}}stochowa University of Technology, 19 Armii Krajowej Ave., 42200 Cz{\c{e}}stochowa, Poland\\
${^3}$National Center for Computational Sciences, Oak Ridge National Laboratory, Oak Ridge, Tennessee 37830, United States\\
${^4}$Department of Electrical and Computer Engineering, North Carolina State University, Raleigh, North Carolina 27606, United States\\
${^5}$Department of Chemistry, North Carolina State University, Raleigh, North Carolina 27695, United States
}

\date{\today}

%%%%%%%%%%%%%%%%%%%%%%%%%%%%%%%%%%%%%%%%%%%%%%%%%%%%%%%%%%%%%%%%%%%%%%%%%%%%%%%%%%%%%%
\begin{abstract}

Decoherence of superconducting qubits is governed by complex mechanisms that yield temporal fluctuations in their relaxation and dephasing properties. However, it is unclear to what extent the environmental dynamics manifest itself in these fluctuations. Here, this question is addressed by investigating informational and temporal structure of long-term empirical relaxation and dephasing times for IBM superconducting quantum processors. The analysis reveals that IBM platform exhibit pronounced decoherence fluctuations with stationary character manifested predominantly during short observational windows. This stochastic behavior is next found to be naturally well-captured by the concept of entropy that describes fluctuations beyond the conventional variability picture. In particular, entropy appears to not only indicate existence of the fluctuations, demonstrating substantial diversity in the effective decoherence conditions, but also allows for tracking changes in the associated environmental configurations. Furthermore, the extension of the entropy based formalism toward conditional mutual information reveals signatures of temporal memory in decoherence times, in line with the observed appreciable autocorrelations. Together, these findings demonstrate that routinely measured decoherence observables may provide extended information on the underlying physical processes, allowing to probe them with open quantum systems {\it e.g.} toward adaptive quantum error mitigation strategies.

\end{abstract}
%%%%%%%%%%%%%%%%%%%%%%%%%%%%%%%%%%%%%%%%%%%%%%%%%%%%%%%%%%%%%%%%%%%%%%%%%%%%%%%%%%%%%%

\maketitle

%%%%%%%%%%%%%%%%%%%%%%%%%%%%%%%%%%%%%%%%%%%%%%%%%%%%%%%%%%%%%%%%%%%%%%%%%%%%%%%%%%%%%%
\section{Introduction}
%%%%%%%%%%%%%%%%%%%%%%%%%%%%%%%%%%%%%%%%%%%%%%%%%%%%%%%%%%%%%%%%%%%%%%%%%%%%%%%%%%%%%%

Quantum computers promise means in solving complex problems that are impractical, or even impossible, to tackle on a classical systems. However, the development of quantum computers faces several practical challenges, among which qubit decoherence remains one of the most significant problems \cite{siddiqi2021,awschalom2025}. Favored these days superconducting qubits, although being fast and scalable, are not exception to this rule. In particular, recent studies show that the relaxation and dephasing decoherence channels of superconducting qubits exhibit strong temporal fluctuations, reflected in the associated $T_{1}$ and $T_{2}$ parameters \cite{carroll2022,martinez2022,martinez2021,burnett2019,klimov2018}. As such, these fluctuations constitute fundamental drawback that directly manifest the underlying quantum environment, limiting fidelity, predictability, control, and reliability of quantum devices \cite{tripathi2025,kono2024}.

The physical origin of the discussed fluctuations is primarily attributed to evolving microscopic environmental mechanisms, particularly the parasitic two-level system (TLS) defects \cite{klimov2018, burnett2019}. In this context, a superconducting qubit cannot always be regarded as interacting with a featureless random noise bath, but rather with an environment possessing a nontrivial microscopic structure. Moreover, as this environment evolves over time, its changing properties influence the relaxation and dephasing characteristics observed during successive qubit measurements. Therefore, it becomes increasingly important to understand the decoherence processes of superconducting qubits not only in terms of the associated time-averaged properties but also through their temporal behavior \cite{kono2024}. Indeed, such an approach may provide deeper insight into the microscopic mechanisms of decoherence and contribute to the development of more effective quantum error correction and mitigation strategies for superconducting qubits \cite{berritta2026,kim2025,saghafi2025,tripathi2025,kono2024,martinez2022}.

This raises an interesting physical question of whether signatures of the underlying environment can be preserved in the experimentally accessible relaxation and dephasing observables of an open quantum system. In other words, this concerns the ability of such measurable traces to survive the coarse-graining inherent in routine measurements. If so, these decoherence observables could serve as effective probes of the hidden environmental dynamics, without requiring full quantum process tomography or explicit microscopic modeling \cite{mohseni2008,schlosshauer2008}. Beyond the practical relevance of this possibility for quantum hardware characterization, such findings could establish a broader conceptual connection between experimentally observed decoherence fluctuations and the physics of open quantum systems.

To address the above question, here the long-term empirical relaxation and dephasing times are analyzed with respect to their informational and temporal structure, as stochastic observables reflecting the changing physical environment of the qubit. Specifically, they are retrieved from the selected IBM quantum platforms, which are equipped with the state-of-the-art superconducting quantum processing units (QPUs) allowing relatively straightforward experimental access to experimental data on the decoherence observables of interest. In this context, the employed approach combines complementary methods originating from statistical physics to investigate how the effective environmental noise may evolve over time, what range of decoherence conditions it produces, and to what extent its influence manifests temporal memory. In other words, such strategy allows to investigate whether routinely measured decoherence times preserve signatures of otherwise inaccessible environmental processes, potentially consistent with its evolution and memory. As a result, the proposed approach is aimed at the identification and quantification of key characteristics of decoherence fluctuations to provide valuable information for future noise characterization and mitigation strategies, particularly through the development of representative device noise models. In this sense, the present work is conceptually related to studies such as \cite{burnett2019}, where fluctuations in effective relaxation properties were linked to hidden environmental dynamics {\it e.g.} spectral instabilities of near-resonant TLS.

%%%%%%%%%%%%%%%%%%%%%%%%%%%%%%%%%%%%%%%%%%%%%%%%%%%%%%%%%%%%%%%%%%%%%%%%%%%%%%%%%%%%%%
\section{Decoherence fluctuations}
%%%%%%%%%%%%%%%%%%%%%%%%%%%%%%%%%%%%%%%%%%%%%%%%%%%%%%%%%%%%%%%%%%%%%%%%%%%%%%%%%%%%%%

In the present study, $T_1$ and $T_2$ are interpreted as experimentally inferred and time-dependent decoherence parameters of an effective open quantum system. In this context, two distinct time variables denoted by $t$ and $t'$ arise, describing the evolution of the effective decoherence conditions and the quantum dynamics of the qubit itself, respectively. Hence, assuming essentially constant conditions during an individual decoherence measurement, the qubit relaxation and dephasing processes can be locally approximated by the following master equation with slowly varying effective dissipative rates:
\begin{eqnarray}
\nonumber
\frac{\partial \rho(t,t')}{\partial t'}
&=& \mathcal{L}(t)\rho(t,t')= -i[H(t),\rho(t,t')] \\
\nonumber
&+&\frac{1}{T_1(t)}\mathcal{D}[\sigma_-]\rho(t,t')
+\frac{1}{2T_\phi(t)}\mathcal{D}[\sigma_z]\rho(t,t').
\label{eq01}
\end{eqnarray}
where $\rho(t,t')$ is the reduced density matrix, $\mathcal{L}(t)$ denotes the time-dependent generator of the open quantum system and $H(t)$ stands for the effective qubit Hamiltonian, assuming $\hbar=1$. Moreover, $\mathcal{D}[L]\rho(t,t') = L\rho(t,t')L^\dagger - \frac{1}{2}\{L^\dagger L,\rho(t,t')\}$ defines the standard Lindblad dissipator, with $L$ being the jump operator and $\sigma_-$ ($\sigma_z$) describing the qubit lowering (Pauli $z$) operator associated with energy relaxation (pure dephasing). In what follows the pure dephasing time $T_\phi(t)$ is given through:
\begin{equation}
\frac{1}{T_2(t)} = \frac{1}{2T_1(t)}+\frac{1}{T_\phi(t)}.
\label{eq02}
\end{equation}

In this interpretation, Eq. (\ref{eq01}) shows that successive measurements of $T_1$ and $T_2$ allow for sampling the temporal variations of the dissipative parameters entering the generator $\mathcal{L}(t)$. As such, their stochastic evolution may encode information about the underlying environmental dynamics, providing potential insight into the dynamics of the effective environmental noise.

%%%%%%%%%%%%%%%%%%%%%%%%%%%%%%%%%%%%%%%%%%%%%%%%%%%%%%%%%%%%%%%%%%%%%%%%%%%%%%%%%%%%%%
\begin{table}[ht!]
\centering
\begin{tabular}{|c|c|c|c|c|c|}
\hline
Period & Qty & Samples & Min ($\mu s$) & Max ($\mu s$) & Mdn ($\mu s$) \\
\hline
\multicolumn{6}{|c|}{\textbf{IBM Torino}} \\
\hline

\multirow{4}{*}{\shortstack{01.12.2023--\\30.11.2025}}
& \multirow{2}{*}{$T_{1}$} & 331702 & 0.94 & 510.73 & 173.22 \\
& & (70301) & (0.94) & (510.73) & (171.49) \\
\cline{2-6}
\cline{2-6}

& \multirow{2}{*}{$T_{2}$} & 331702 & 0.13 & 521.32 & 130.26 \\
& & (81821) & (0.13) & (521.32) & (130.41) \\
\hline

\multicolumn{6}{|c|}{\textbf{IBM Fez}} \\
\hline

\multirow{4}{*}{\shortstack{01.06.2024--\\31.05.2026}}
& \multirow{2}{*}{$T_{1}$} & 405522 & 0.51 & 459.03 & 136.80 \\
& & (87457) & (0.51) & (459.03) & (135.82) \\
\cline{2-6}
\cline{2-6}

& \multirow{2}{*}{$T_{2}$} & 405490 & 0.32 & 463.25 & 96.62 \\
& & (92749) & (0.32) & (463.25) & (96.48) \\
\hline

\end{tabular}
\caption{Statistics of the $T_1$ and $T_2$ times (Qty), representing physical quantities empirically inferred from the calibration records of the IBM Torino and Fez QPUs over two separate 24-month periods (Period). The presented data include the number of retrieved measurement samples (Samples), the minimum (Min) and maximum (Max) time values, and their medians (Mdn). Values outside parentheses correspond to the raw datasets, whereas those in parentheses represent the datasets after duplicate removal.}
\label{tab01}
\end{table}
%%%%%%%%%%%%%%%%%%%%%%%%%%%%%%%%%%%%%%%%%%%%%%%%%%%%%%%%%%%%%%%%%%%%%%%%%%%%%%%%%%%%%%

Here, the empirical $T_1$ and $T_2$ times are retrieved from the experimental calibration measurements of the IBM QPUs through the IBM Qiskit computational framework \cite{javadi-abhari2024}. Specifically, the IBM Torino and Fez QPUs are chosen for the analysis, representing the Heron-type architecture of the first and second revisions, respectively. At the time of data collection, these processors ranked among the newest freely accessible IBM QPUs, with Torino comprising 133 and Fez 156 superconducting qubits. In the context of the present analysis, such relatively large qubit count provide extensive statistical datasets, enabling characterization of the fluctuations across multiple qubits and extended observation periods. Detailed information about these devices can be found in \cite{aboughanem2025} and the statistics of the collected data are presented in Table \ref{tab01}. Here, the calibration measurements are sampled at 6 hour intervals from the IBM data spanning two separate 24 month periods, one for each QPU. This provides a trade-off between the number of new samples and the size of the corresponding datasets. In other words, shorter sampling intervals would mainly retrieve values from previous calibrations, increasing the dataset sizes without providing substantially more new samples. Such process yields over 300,000 data points for the $T_1$ and $T_2$ times of IBM Torino, and around 400,000 corresponding results for IBM Fez.

However, the collected samples still contain duplicate data occurring due to the long intervals between calibrations of IBM machines. Only unique data points are considered for further analysis, while the duplicates are removed, reducing the total number of decoherence time measurements below 100,000 points, for each one of the QPUs. In contrast to the raw datasets, their numbers vary among type of the decoherence observable as well as the QPU architecture. Nonetheless, this is attributed to device readout errors and missing data, which are not expected to notably influence the present analysis outcomes. In fact, the removal of duplicates is further justified by the fact that repeated calibration records do not represent new and unique experimental measurements. As shown in Table \ref{tab01}, duplicate removal does not change much the qualitative behavior of the datasets, with only extremely small quantitative deviations in some statistics. The obtained values of $T_1$ and $T_2$ also satisfy Eq. (\ref{eq02}), yielding positive values of the resulting pure dephasing time, given by $T_\phi$, for all matching pairs of decoherence times.

Interestingly, the presented results already indicate substantial decoherence fluctuations in the analyzed IBM QPUs, with normalized fluctuations reaching approximately 300–480\% of the corresponding median values. The observed variability can be considered broad but is qualitatively supported by previous experimental studies. In particular, Kim {\it et al.} observed $T_1$ fluctuations of a similarly substantial magnitude on a six qubit IBM platform, with normalized ranges exceeding 100\% of the corresponding median values \cite{kim2025}. Older public IBM QPUs were also addressed, exhibiting notable $T_1$ and $T_2$ fluctuations as presented in \cite{carroll2022} and \cite{baheri2022}. Comparable behavior was additionally found on a dedicated experimental setups, with Kono {\it et al.} \cite{kono2024} showing recently relative standard deviations of approximately 13-29\% for $T_1$ and 13-38\% for $T_2$ time. Moreover, Van Damme {\it et al.} \cite{vandamme2024} observed fluctuations of approximately 20 $\mu$s in both quantities, including an abrupt change in the average $T_2$ corresponding to six standard deviations. More recently, Berritta {\it et al.} \cite{berritta2026} reported fluctuations approaching an order of magnitude on timescales of tens of milliseconds, while Dane {\it et al.} \cite{dane2026} investigated substantial $T_1$ variability in high-coherence superconducting qubits. Importantly, all the above results are in line with the seminal observations of the decoherence time fluctuations made by Klimov {\it et al.} \cite{klimov2018}, reporting variations in the $T_1$ time reaching an order of magnitude, and Burnett {\it et al.} \cite{burnett2019}, identifying changes exceeding a factor of two with relative standard deviations of approximately 20-22\%. Although differences in observation periods, sampling procedures and statistical measures prevent a direct quantitative comparison, these findings establish that substantial decoherence time fluctuations are a recurring feature of superconducting qubit operation.

Moreover, the observed fluctuations are also found to be heterogeneous, as it may be expected from the differences in local noise environments and decoherence mechanisms affecting individual qubits within the same QPU. Specifically, pure dephasing dominates over the relaxation contribution to the total transverse decoherence rate for the majority of qubits in both analyzed IBM QPUs. This can be reflected by the mean pure-dephasing fraction, given by $\overline{\rho_\phi}=\overline{1-T_2/(2T_1)}$, which exhibits median values of 0.54 and 0.59 for IBM Torino and Fez QPUs, respectively. In addition, approximately 65.4\% and 75\% of their qubits show $\overline{\rho_\phi}>0.5$, indicating that the relative contributions of the two decoherence mechanisms vary considerably across individual qubits.

%%%%%%%%%%%%%%%%%%%%%%%%%%%%%%%%%%%%%%%%%%%%%%%%%%%%%%%%%%%%%%%%%%%%%%%%%%%%%%%%%%%%%%
\section{Time homogeneity}
%%%%%%%%%%%%%%%%%%%%%%%%%%%%%%%%%%%%%%%%%%%%%%%%%%%%%%%%%%%%%%%%%%%%%%%%%%%%%%%%%%%%%%

To further characterize the observed decoherence fluctuations in the IBM QPUs, it is instructive to investigate the time homogeneity of the effective decoherence parameters associated with the generator $\mathcal{L}(t)$ in Eq. (\ref{eq01}). Such approach allows to distinguish fluctuations occurring within a stable regime from those potentially associated with the evolution of the qubit environment. Hence, it provides an additional insight into whether the properties of the dissipative rates, governing the qubit dynamics, remain stable over time.

\begin{figure*}[ht!]
    \includegraphics[width=\textwidth]{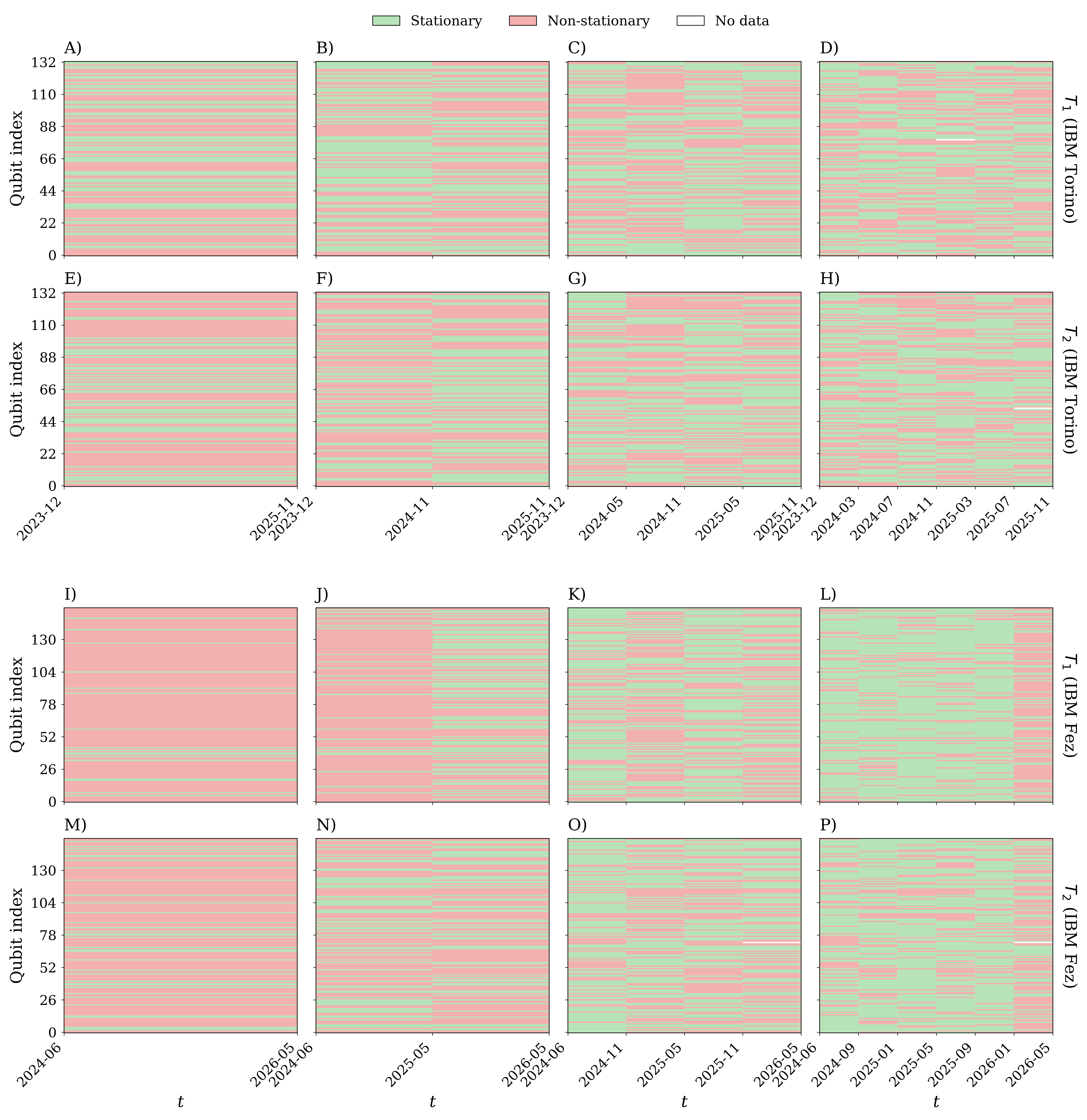}
    \caption{Stationarity heatmaps for the relaxation ($T_1$) and dephasing ($T_2$) times of the IBM Torino and Fez QPUs. The results are depicted as a function of qubit index and various observational windows of 24 months (A, E, I, M), 12 months (B, F, J, N), 6 months (C, G, K, O), and 4 months (D, H, L, P). Green and red indicate stationary and nonstationary behavior, respectively, while white denotes missing data.}
    \label{fig01}
\end{figure*}

In Fig. \ref{fig01}, the stationarity heatmaps are presented for the analyzed QPUs, considering observation windows of 24, 12, 6, and 4 months, as selected from the total 24 month data. These observational windows are assumed to trace the character of the collected samples over various time ranges. The resulting stationarity heatmaps are presented with respect to the qubit index for both relaxation as well as dephasing times, as obtained through the combined augmented Dickey–Fuller (ADF) and Kwiatkowski–Phillips–Schmidt–Shin (KPSS) tests. These tests are employed due to their complementary null hypotheses, with ADF testing for the presence of a unit root and KPSS testing for stationarity. In this context, a given dataset is considered stationary only when the ADF test rejects the unit-root hypothesis and the KPSS test do not reject the stationarity hypothesis. Otherwise, the dataset is classified as not satisfying the adopted stationarity criterion.

The results presented in Fig. \ref{fig01} clearly indicate that more observational windows exhibit stationarity of the associated data when they become shorter. This is particularly well visible for the results corresponding to the IBM Fez QPU, reflecting the fact that shorter observational windows are less likely to capture some long-term changes in the statistical character of the decoherence parameters. Hence, it can be suggested that the effective noise environment remains relatively stable over shorter timescales, while its evolution introduces changes in the discussed properties over longer periods. This behavior is heterogeneous not only across observational windows of the same size but also across individual qubits, additionally suggesting that the temporal evolution of the noise is not uniform throughout the considered IBM QPUs. Additionally, the stationarity differs between $T_1$ and $T_2$ times, indicating that the mechanisms governing relaxation and dephasing channels may exhibit different temporal characteristics. Nonetheless, the nonstationary behavior is also identified in the shortest observational windows, meaning that changes in the decoherence conditions may also occur on small timescales.

Importantly, the above observations show much more complex temporal structure of analyzed data than it was previously suggested {\it e.g.} in terms of the older IBM QPUs \cite{baheri2022}. In particular, it can be argued here that the global behavior of the decoherence times cannot generally be regarded as stationary. In fact, based on the presented results, the stationary behavior has relatively local character restricted to specific observational windows and individual qubits. In a consequence, the temporal stability of the qubit environment should not be assumed uniformly across an entire QPUs or over extended periods of their operation.

%%%%%%%%%%%%%%%%%%%%%%%%%%%%%%%%%%%%%%%%%%%%%%%%%%%%%%%%%%%%%%%%%%%%%%%%%%%%%%%%%%%%%%
\section{Fluctuation diversity}
%%%%%%%%%%%%%%%%%%%%%%%%%%%%%%%%%%%%%%%%%%%%%%%%%%%%%%%%%%%%%%%%%%%%%%%%%%%%%%%%%%%%%%

In the context of already presented observations it is now clear that analyzed $T_1$ and $T_2$ times may contain some useful insights about the noise. However, these findings are mostly qualitative and do not directly reveal how much potential information about the environment may be preserved in the fluctuations of the dissipative parameters associated with the generator $\mathcal{L}(t)$. Of particular importance is the richness of the effective environmental conditions experienced by the qubit, which cannot be fully captured by average decoherence times but may instead be reflected in the diversity of their fluctuations. In a convenient manner, this aspect can be naturally characterized and quantified using the concept of Shannon entropy \cite{shannon1948}:
\begin{eqnarray}
H=-\sum_{i=1}^{N}p_{i}\log_2{p_{i}},
\label{eq03}
\end{eqnarray}
which provides a fundamental measure of the aforementioned diversity in stochastic data \cite{gupta2024}. In this context, $p_{i}$ in Eq. (\ref{eq03}) represents the empirical probability of observing a decoherence time value within the $i$-th discretized state (bounded by an interval of width $W$), with $N$ denoting the total number of such states. As such, lower entropy indicates that the observed decoherence times are concentrated around a limited value set, whereas higher entropy reflects a greater diversity of the outcomes. In this framework, to provide most reliable results on equal footing, the number of states assumed for the calculations is $N=30$, as determined within an in-house discretization method that accounts for the shape of the underlying distribution. This choice provides compromise between the state population and the resolution of the distribution, being in line with the estimates of the Vellemann formula for large datasets \cite{dogan2010}. Note that since the logarithm base in Eq. (\ref{eq03}) is chosen to be $2$, the entropy is expressed in bits throughout the present study.

\begin{figure}[ht!]
    \centering
    \includegraphics[width=\columnwidth]{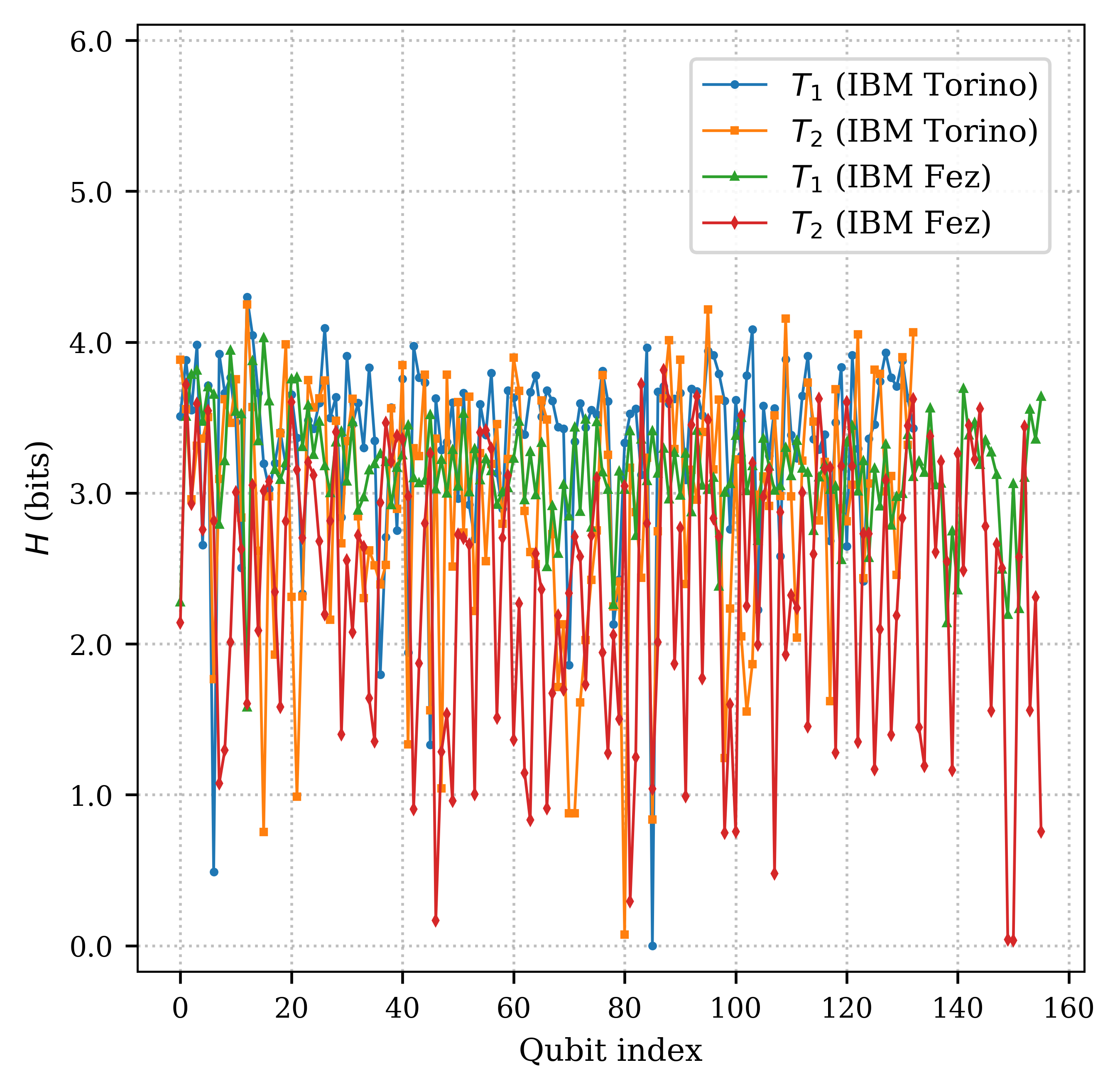}
    \caption{Shannon entropy ($H$) of the relaxation ($T_1$) and dephasing ($T_2$) times as a function of qubit index for the IBM Torino and Fez QPUs. The results are depicted for the 24 months observational window.}
    \label{fig02}
\end{figure}

\begin{figure*}[ht!]
    \includegraphics[width=\textwidth]{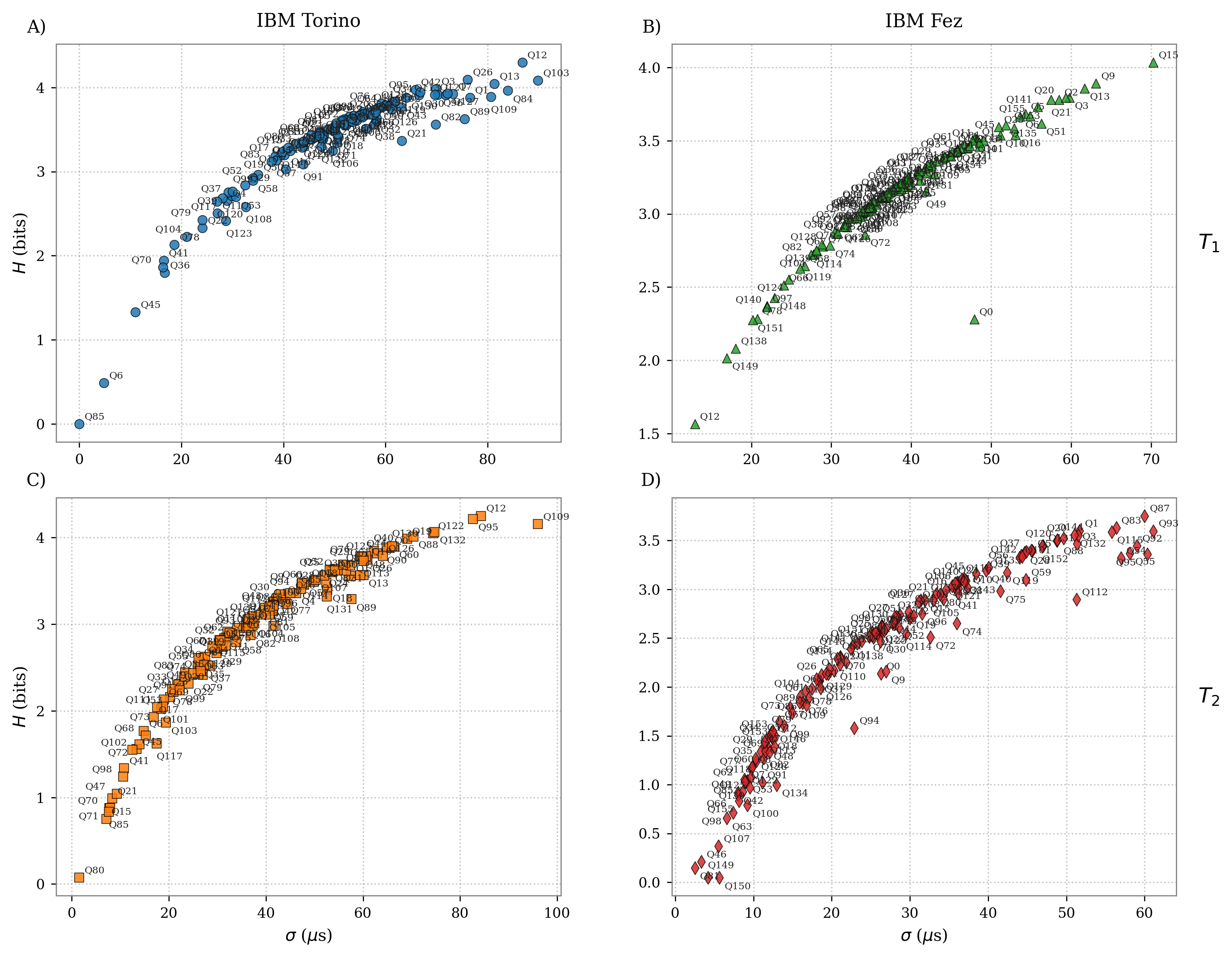}
    \caption{Shannon entropy ($H$) as a function of standard deviation ($\sigma$) for the relaxation ($T_1$) and dephasing ($T_2$) times of the IBM Torino and Fez QPUs. Each data point represents an individual qubit, with the corresponding number indicating its index.}
    \label{fig03}
\end{figure*}

In Fig. \ref{fig02} the entropy of measured decoherence times is plotted against the qubit index for both IBM QPUs discussed here. For the vast majority of the qubits, the analyzed measure is non-zero, with its values for $T_1$ times varying within a relatively high and narrow range and the corresponding estimates for $T_2$ times exhibiting occasional and pronounced drops to low levels. Note that varying the number of discretized states does not substantially change the qualitative behavior of the Shannon entropy, meaning that the observed features of this measure are somewhat robust against the chosen resolution, despite its slight increase in value with an increasing number of states. In general, this indicates that decoherence times of the analyzed qubits are distributed across multiple discretized states with notable probabilities, reinforcing the observed existence of their fluctuations. In this regard, the single case of zero entropy observed for one of the IBM Torino qubits appears to reflect the exceptional confinement of the measured $T_1$ values within a single discretization interval rather than the absence of fluctuations. At the same time the presented results show that relaxation and dephasing channels are potentially governed by a different decoherence mechanism, suggesting their distinct feedback to the environmental noise. In detail, the relatively uniform entropy values across different qubits for the $T_{1}$ times suggest that these qubits respond similarly to rich and effective environmental conditions of noisy QPUs with comparable qubit designs, fabrication processes as well as shared electromagnetic and cryogenic settings. In other words, they may be subject to similar noise mechanisms, reflecting common characteristics of device architecture, fabrication processes and operating conditions. However, it should be noted that presented observations does not simultaneously indicate type or number of noise sources. For example, the analyzed qubits may be affected by several mechanisms at once, such as TLS, quasiparticles and Purcell loss, or by a single dominant and volatile noise source. On the other hand, the entropy estimates for the $T_{2}$ times are visibly more volatile, varying much strongly between qubits. Of particular interest are the occasional entropy reductions that, according to Eq. (\ref{eq02}),  may partly reflect the additional contribution of pure dephasing to the fluctuations of $T_2$.

\begin{figure*}[p]
    \includegraphics{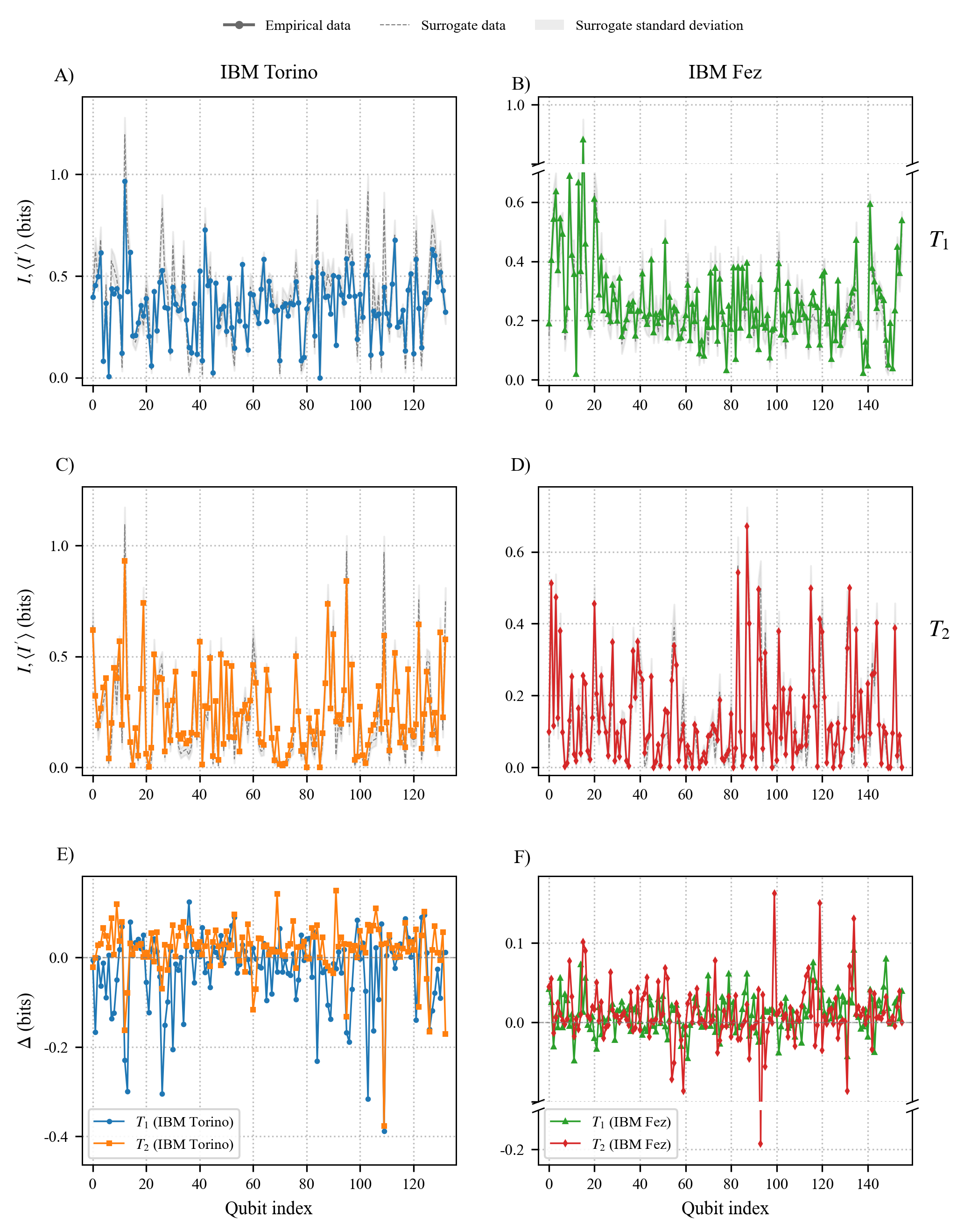}
    \caption{Conditional mutual information ($I$) of the relaxation ($T_1$) and dephasing ($T_2$) times as a function of qubit index for the IBM Torino and Fez QPUs (A-D). The results for empirical data ($I$) a marked by solid colored lines, while estimates for surrogate data ($\langle I' \rangle$) are depicted by dashed gray lines along with the corresponding standard deviation ($\sigma'$). For convenience, the difference between the results for empirical and surrogate data ($\Delta$) is also presented (E, F).}
    \label{fig04}
\end{figure*}

In what follows, the discussed findings simultaneously suggest an increased diversity of fluctuations, with respect to the interpretation of entropy initially introduced here. This is in line with the observation that the corresponding relaxation and dephasing channels are not restricted to a narrow range of environmental conditions. Yet, it also suggests an increased effective number of distinguishable decoherence outcomes, as defined by the increased Hill diversity number, $D=2^H$. While they cannot yet be interpreted as a distinct environmental state, it still appears that the observed decoherence behavior is not adequately represented by only a few characteristic relaxation or dephasing regimes. Interestingly this observation goes well beyond the typical picture of data variability, conventionally captured by the standard deviation ($\sigma$). In Fig. \ref{fig03}, the relation between the calculated Shannon entropy and the corresponding standard deviation of $T_1$ and $T_2$ times is plotted for all qubits of the considered IBM QPUs. Interestingly, most of the results are clustered around the logarithmic trend expected for Gaussian distributions, which maximize differential entropy for a given variance according to the maximum entropy theorem \cite{presse2013,jaynes1957}:
\begin{equation}
H \approx \frac{1}{2}\log_2\left(2\pi e\sigma^2\right)
- \log_2\left(W\right).
\label{eq04}
\end{equation}
However, some of the results are still visibly located below this theoretical curve, with most of the largest discrepancies observed for the $T_1$ and $T_2$ times of IBM Torino and Fez, respectively. This behavior indicates departure from the Gaussian character of the underlying distributions, which cannot be adequately captured by the standard deviation alone. As such, it also follows previous similar observations \cite{drzazga2026}, showing that entropy carries additional qualitative information about the analyzed fluctuations by accounting not only for their dispersion but also for the informational complexity. In detail, the analysis of the distributions corresponding to entropy deficits below the 2.5th and above the 97.5th percentiles reveals that the former indeed exhibit Gaussian-like behavior, while the latter resemble bimodal distributions. From a physical perspective, the emergence of such bimodal behavior may indicate the influence of two decoherence regimes, potentially reflecting changes in the microscopic configuration of the qubit environment.

%%%%%%%%%%%%%%%%%%%%%%%%%%%%%%%%%%%%%%%%%%%%%%%%%%%%%%%%%%%%%%%%%%%%%%%%%%%%%%%%%%%%%%
\section{Temporal memory}
%%%%%%%%%%%%%%%%%%%%%%%%%%%%%%%%%%%%%%%%%%%%%%%%%%%%%%%%%%%%%%%%%%%%%%%%%%%%%%%%%%%%%%

In the context of the above, the temporal structure of decoherence times also motivates an analysis that accounts for the potential regularities in fluctuations that distinguish them from unstructured random variations. Specifically, such patterns may originate from the mentioned qubit environment, giving rise to different degrees of temporal dependence in the measured parameters. In the framework of introduced entropy formalism, this aspect can be addressed by investigating the temporal memory of measured decoherence times. In particular, the Shannon entropy allows to construct the conditional mutual information ($I$) measure, given by:
\begin{eqnarray}
\nonumber
I &=& H(T_{n-1},T_n) + H(T_n,T_{n+1}) - H(T_n) \\
&-& H(T_{n-1},T_n,T_{n+1}),
\label{eq05}
\end{eqnarray}
where $T_n$ denotes the measured $T_1$ or $T_2$ with observational index $n$. In this manner, the conditional mutual information quantifies the dependence between past and future decoherence time values that cannot be explained by the intermediate measurement alone. Consequently, non-zero values of $I$ may indicate the presence of temporal correlations beyond those captured by consecutive measurements, suggesting memory effects in the decoherence times. In this regard, the corresponding calculations are performed for $N=15$ states, constituting half the number of states assumed for the Shannon entropy analysis. This is done to avoid too sparse distribution histogram, that becomes notably fine for the triples of Eq. (\ref{eq05}).

In Fig. \ref{fig04} (A)-(D), the results for the conditional mutual information of relaxation and dephasing times are presented. Most importantly, all the obtained values are positive, pointing to the potential existence of temporal memory effects. Similarly to the previous Shannon entropy analysis, this qualitative feature does not change with the number of selected states, {\it i.e.} $I$ remains positive independently of the assumed states. However, when more states are considered the conditional mutual information becomes higher and more compacted around certain values. Still, even for the presented results, $I$ varies within only one bit range and no major differences between the sets for $T_1$ and $T_2$ parameters are noticeable. To further validate the observed behavior these results are compared against surrogate data generated by randomly shuffling the empirical $T_1$ or $T_2$ values 1000 times and shown in Fig. \ref{fig04} (A)-(D) by the dashed grey lines along with the corresponding standard deviation ($\sigma'$). The comparison reveals that considerable fraction of the analyzed qubits exhibit positive deviations from the surrogate level, as quantified by the difference ($\Delta$) between the empirical ($I$) and mean surrogate ($\langle I' \rangle$) conditional mutual information depicted in Fig. \ref{fig04} (E)-(F). This suggests that although discussed effects are not equally pronounced across the analyzed qubits, reflecting potential differences in their local environments, the signatures of temporal memory are nevertheless discernible.

\begin{figure}[ht!]
    \includegraphics[width=\columnwidth]{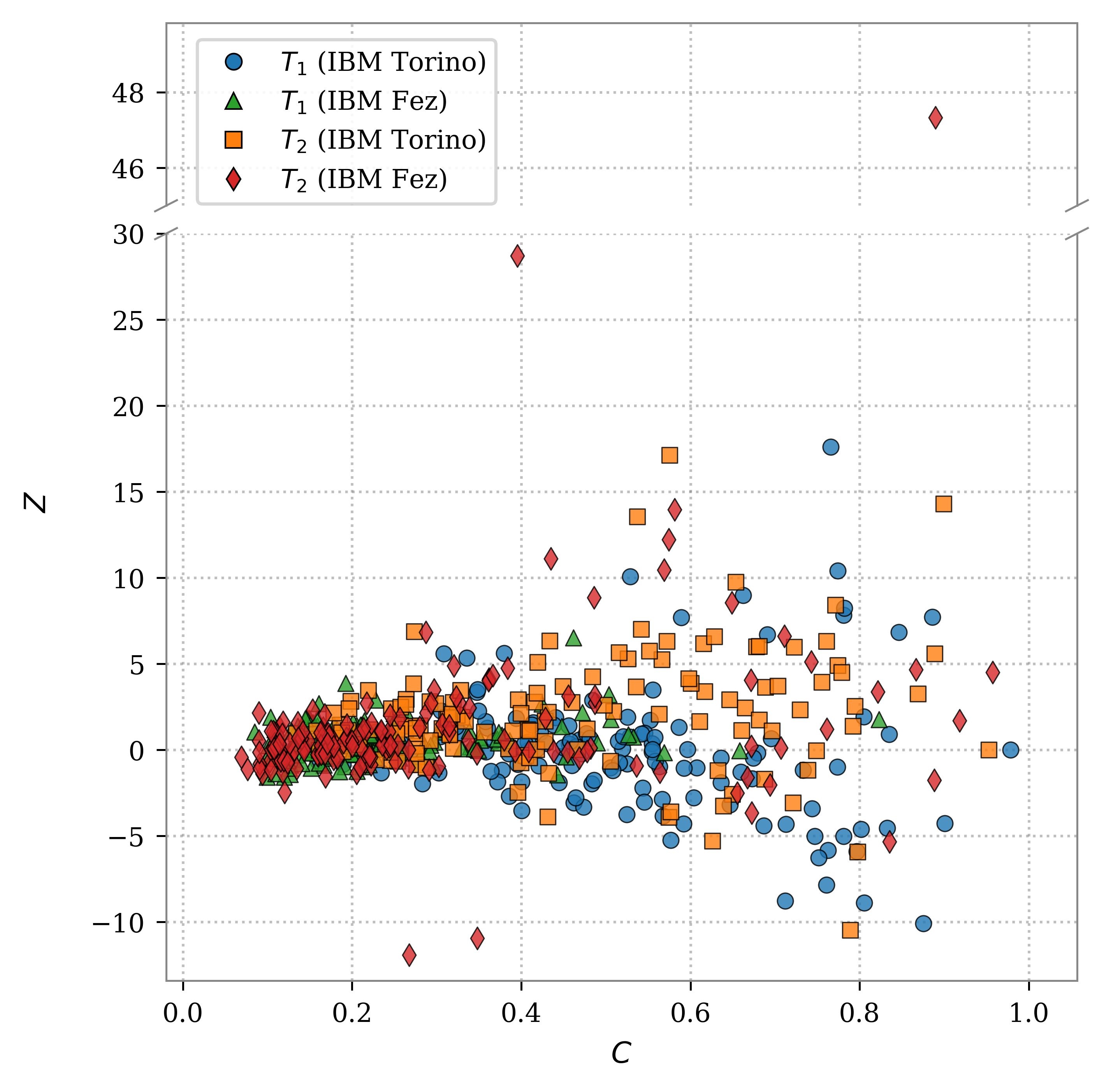}
    \caption{Standardized conditional mutual information ($Z$) as a function of the maximum absolute value of the autocorrelation function ($C$) for the relaxation ($T_1$) and dephasing ($T_2$) times of the IBM Torino and Fez QPUs.}
    \label{fig05}
\end{figure}

Interestingly, a similar picture of temporal memory can be drawn from the conventional autocorrelation analysis. In Fig. \ref{fig05}, the standardized conditional mutual information ($Z$):
\begin{equation}
Z = \frac{I - \langle I' \rangle}
{\sigma'},
\label{eq06}
\end{equation}
is plotted as a function of the maximum absolute value of the autocorrelation function $C=\max\limits_{1 \leq m \leq 20} |C(m)|$, where:
\begin{equation}
C(m) = \frac{\sum_{n=1}^{M-m}(T_n-\bar{T})(T_{n+m}-\bar{T})}
{\sum_{n=1}^{M}(T_n-\bar{T})^2}.
\label{eq07}
\end{equation}
In Eq. (\ref{eq07}), $\bar{T}$ stands for the mean of the given decoherence time dataset, with $M$ and $m$ denoting the total number of observations and the lag between them, respectively. Note that due to the irregular intervals between successive calibration measurements, $m$ is interpreted as an observational index rather than a fixed time interval. Moreover, $C$ is determined only over the first 20 lags, as extending this range does not qualitatively affect the obtained results.

In particular, the results in Fig. \ref{fig05} show appreciable autocorrelation for most of the considered qubits, indicating that successive decoherence measurements are not temporally independent. However, the magnitude of these correlations varies strongly with the qubit index, from values close to zero to almost unity in some cases. Interestingly, such strong autocorrelations are sometimes accompanied by particularly large positive deviations of the conditional mutual information. Still, the correspondence between two considered measures is not straightforward, suggesting that they may provide complementary information about the temporal structure of the analyzed decoherence fluctuations.

%%%%%%%%%%%%%%%%%%%%%%%%%%%%%%%%%%%%%%%%%%%%%%%%%%%%%%%%%%%%%%%%%%%%%%%%%%%%%%%%%%%%%%
\section{Summary and Conclusions}
%%%%%%%%%%%%%%%%%%%%%%%%%%%%%%%%%%%%%%%%%%%%%%%%%%%%%%%%%%%%%%%%%%%%%%%%%%%%%%%%%%%%%%

In the present study, a comprehensive analysis of fluctuations in the relaxation and dephasing times of superconducting qubits was conducted for the selected IBM QPUs. By treating the decoherence times as experimentally accessible quantities determining the dissipative rates of a time-dependent open quantum system generator, it was possible to investigate their behavior within the framework originating from the statistical physics. In this context, particular attention was given to the entropy based formalism, which proved to be a particularly useful approach for characterizing these fluctuations.

In detail, it was shown that the selected IBM QPUs exhibit pronounced fluctuations in the decoherence times, consistent with earlier similar observations for older IBM platforms \cite{kim2025, carroll2022, baheri2022} and independent experimental setups \cite{ berritta2026, dane2026, kono2024, vandamme2024, burnett2019, klimov2018}. Importantly, the conducted analysis also revealed that decoherence time fluctuations are not always stationary and approach this limit mainly for a short observational windows, in contrast to some of these earlier studies \cite{baheri2022}. Motivated by the observed stochastic nature of these fluctuations, their diversity was quantified using the Shannon entropy, to extract more information about the underlying physical processes governing the observed behavior of decoherence times. The entropy measure was found to be a convenient indicator of fluctuations, reinforcing their existence in IBM QPUs and providing qualitative insight beyond conventional variability measures. Of particular importance was detection of potential changes in microscopic configuration of the qubit environment. Moreover, the entropy based framework, extended to the conditional mutual information measure, allowed to identify signatures of the temporal memory in decoherence times, consistent with the observed appreciable autocorrelations.

As such, these findings connect naturally to the potential of using open quantum systems as a probe of the environment of the qubits, rather than treating noise exclusively as an unwanted disturbance. In particular, this paves the way to theoretical models of the temporal evolution of decoherence times, and the associated noise, that could be used for developing new adaptive quantum error mitigation strategies. However, before that, it would be particularly beneficial to verify the presented observations using more densely sampled decoherence time trajectories. The current analysis may be naturally limited by the relatively coarse-grained decoherence trajectories, potentially obscuring correlations and temporal effects occurring on a shorter timescale. Here of special interest may be the fact that reported positive values of conditional mutual information can be still subject to finite-sample bias of the employed estimator and denser samples should allow for more representative analysis. Moreover, a natural extension would also involve the implementation of a stochastic models for the fluctuating dissipative parameters, aimed at more detailed investigation of the nature of the observed temporal dependencies.

%%%%%%%%%%%%%%%%%%%%%%%%%%%%%%%%%%%%%%%%%%%%%%%%%%%%%%%%%%%%%%%%%%%%%%%%%%%%%%%%%%%%%%
\section*{Acknowledgments}
%%%%%%%%%%%%%%%%%%%%%%%%%%%%%%%%%%%%%%%%%%%%%%%%%%%%%%%%%%%%%%%%%%%%%%%%%%%%%%%%%%%%%%

S.K. would like to acknowledge the support of  the U.S. Department of Energy (DOE) Office of Basic Energy Sciences, under grant number DESC0026309. M.S would like to acknowledge the use of resources of the Oak Ridge Leadership Computing Facility at the Oak Ridge National Laboratory, which is supported by the Office of Science of the U.S. Department of Energy under Contract No. DE-AC05-00OR22725. This manuscript has in part been authored by UT-Battelle, LLC under Contract No. DE-AC05-00OR22725 with the U.S. Department of Energy. The United States Government retains and the publisher, by accepting the article for publication, acknowledges that the U.S. Government retains a non-exclusive, paid up, irrevocable, world-wide license to publish or reproduce the published form of the manuscript, or allow others to do so, for U.S. Government purposes. The Department of Energy will provide public access to these results of federally sponsored research in accordance with the DOE Public Access Plan
\href{http://energy.gov/downloads/doe-publicaccess-plan}{(see link)}.

%%%%%%%%%%%%%%%%%%%%%%%%%%%%%%%%%%%%%%%%%%%%%%%%%%%%%%%%%%%%%%%%%%%%%%%%%%%%%%%%%%%%%%
\bibliographystyle{apsrev}
\bibliography{manuscript}
\end{document}